\documentclass[aps,prb,twocolumn,superscriptaddress]{revtex4-2}
\usepackage{graphicx}
\usepackage{epstopdf}
\usepackage{amsmath}
\usepackage{appendix}
\usepackage{color}
\usepackage[colorlinks,linkcolor=blue,anchorcolor=blue,citecolor=blue,urlcolor=blue]{hyperref}
\usepackage{orcidlink}

\begin{document}

\title{ CrB\(_4\): An Ambient-Pressure Candidate for Unconventional Superconductivity Promoted by Altermagnetic Spin Fluctuations }

\author{Shu-Xiang Qiao}
\affiliation{School of Physics and Key Laboratory of Quantum State Construction and Manipulation (Ministry of Education), Renmin University of China, Beijing 100872, China}
\author{Peng-Jie Guo}
\email{guopengjie@ruc.edu.cn}
\affiliation{School of Physics and Key Laboratory of Quantum State Construction and Manipulation (Ministry of Education), Renmin University of China, Beijing 100872, China}
\author{Yi-Yan Wang}
\affiliation{Key Laboratory of Materials Physics, Ministry of Education, School of Physics, Zhengzhou University, Zhengzhou 450001, China}
\author{Ze-Feng Gao}
\affiliation{School of Physics and Key Laboratory of Quantum State Construction and Manipulation (Ministry of Education), Renmin University of China, Beijing 100872, China}
\author{Miao Gao}
\affiliation{Department of Physics, School of Physical Science and Technology, Ningbo University, Zhejiang 315211, China}
\author{Zhong-Yi Lu}
\email{zlu@ruc.edu.cn}
\affiliation{School of Physics and Key Laboratory of Quantum State Construction and Manipulation (Ministry of Education), Renmin University of China, Beijing 100872, China}
\affiliation{Hefei National Laboratory, Hefei 230088, China}
\date{\today}

\begin{abstract}

The search for new unconventional superconductors remains a central topic in condensed-matter physics. Recently, altermagnetism—a magnetic phase that combines the spin splitting characteristic of ferromagnets with the zero net magnetization of antiferromagnets—has been theoretically proposed and experimentally established, raising the important question of whether altermagnetic spin fluctuations can promote unconventional superconductivity. Although this mechanism has been explored in the Lieb lattice model and high-pressure MnB$_4$, identifying a real material that can host superconductivity promoted by altermagnetic spin fluctuations at ambient pressure remains a major challenge. Here, we identify orthorhombic CrB$_4$ as a promising ambient-pressure candidate. First-principles calculations reveal an intra-unit-cell altermagnetic instability. Based on a material-specific two-Cr, eight-orbital Wannier Hamiltonian, we find that the bare multiorbital susceptibility predominantly favors the intra-unit-cell staggered magnetic channel while retaining substantial weight at finite momenta. The corresponding linearized superconducting gap equation identifies an even-parity spin-singlet pairing instability as the leading channel over the competing spin-triplet channels. A complementary projection of the short-range exchange interaction further identifies an $A_g$ extended-$s$-wave state as the most likely leading pairing state. Our findings therefore highlight CrB$_4$, which has already been synthesized in single-crystalline form, as an experimentally accessible and promising ambient-pressure platform for exploring unconventional superconductivity promoted by altermagnetic spin fluctuations.
\end{abstract}

\maketitle

\textit{Introduction} Conventional superconductivity is well described by the Bardeen--Cooper--Schrieffer theory and its quantitative extension within the Migdal--Eliashberg framework. In this picture, phonon-mediated attractive interactions bind electrons with opposite momenta and opposite spins into Cooper pairs \cite{BCS1957,McMillan1968,AllenDynes1975,Carbotte1990}. In many strongly correlated materials, including heavy-fermion compounds, cuprates, iron-based superconductors, and nickelates, however, superconductivity commonly emerges in proximity to magnetic instabilities and often exhibits anisotropic or sign-changing pairing gaps \cite{Stewart1984,Mathur1998,CeSiI,BednorzMuller1986,Kamihara2008,Keimer2015,Hirschfeld2011,Ni1,Ni2,Ni3}. In such systems, repulsive electronic interactions can generate effective attraction in selected Cooper-pairing channels through their momentum-, spin-, and orbital-dependent structures \cite{KohnLuttinger1965,SigristUeda1991,Scalapino2012,JiangPRL}. Spin fluctuations provide an important realization of this mechanism: ferromagnetic fluctuations concentrated near $\mathbf q=0$ generally favor odd-parity spin-triplet pairing, whereas antiferromagnetic fluctuations at finite wave vector $\mathbf Q$ tend to promote sign-changing even-parity spin-singlet pairing \cite{Berk1966,FayAppel1980,Saxena2000,Aoki2001,MonthouxLonzarich2001,Kuroki2008,Graser2009,Kemper2010,CaoPRB}.

In recent years, altermagnetism has emerged as a new magnetic phase that combines the spin splitting characteristic of ferromagnets with the zero net magnetization of antiferromagnets \cite{QAHAM,AMAI}, and has received experimental support in candidate materials such as MnTe and CrSb \cite{Smejkal2022Beyond,Smejkal2022Landscape,Mazin2022,Song2025Review,Krempasky2024,Lee2024,Reimers2024,Regmi2025}. Its distinctive momentum-dependent spin splitting can generate rich spin-transport and topological responses, while its coupling to other ordered states may give rise to new quantum phases \cite{QAHAM,valleyhall1,valleyhall2,QSH1,QSH2,AMCDW}. In particular, the interplay between altermagnetism and superconductivity has attracted considerable attention. Theoretical studies have predicted orientation-dependent Josephson effects, finite-momentum Cooper pairs, Majorana boundary states, and competing extended-$s$-, $d$-, and $p$-wave pairing channels \cite{Ouassou2023,ZhangFinite2024,Ghorashi2024,Giil2024,Lu2024,Chakraborty2024,Minmodels,Chakraborty2025,Pupim2025}. Wu \textit{et al.} further showed that short-range altermagnetic spin fluctuations on a Lieb lattice favor intersublattice spin-singlet $s'$- or $d'$-wave pairing, whereas longer-range fluctuations can restore a spin-triplet $p$-wave tendency \cite{Wu2025}. These studies suggest that altermagnetic spin fluctuations can provide a distinct pairing mechanism for unconventional superconductivity.

At the material level, recent experiments have observed superconductivity in MnB$_4$ above approximately 30~GPa, with an onset transition temperature reaching about 14.2~K near 150~GPa \cite{WenMnB4}. The calculated electron-phonon coupling (EPC) is too weak to account for this transition, whereas first-principles calculations and low-energy pairing analyses suggest that the high-pressure superconductivity may instead originate from altermagnetic spin fluctuations \cite{MnB4}. Extreme-pressure experiments, however, typically involve microscopic sample volumes and may introduce pressure gradients, while also severely restricting momentum-resolved, phase-sensitive, and magnetic-fluctuation measurements. It is therefore crucial to identify, among experimentally synthesized compounds, a candidate system that can host altermagnetic-spin-fluctuation-promoted unconventional pairing at ambient pressure. Such a material would enable direct tests of this pairing mechanism and help elucidate the intrinsic connection between altermagnetism and unconventional superconductivity.

In this Letter, we investigate superconducting pairing promoted by altermagnetic spin fluctuations in experimentally synthesized CrB$_4$ at ambient pressure \cite{Andersson1968,Niu2012}. Our calculations reveal a pronounced intra-unit-cell altermagnetic instability together with very weak EPC. By solving the multiorbital linearized gap equation, we find that the leading pairing instabilities belong to the even-parity spin-singlet sector. A complementary analytical projection of the short-range exchange interaction further identifies an $A_g$ extended-$s$-wave state as the leading pairing candidate. These results establish CrB$_4$ as a promising ambient-pressure candidate for unconventional superconductivity promoted by altermagnetic spin fluctuations and motivate experimental searches for superconductivity and an anisotropic extended-$s$-wave gap in this material.

\textit{Candidate materials.} Superconductivity has been experimentally observed in MnB$_4$ under high pressure, and theoretical calculations have attributed it to pairing mediated by altermagnetic spin fluctuations \cite{WenMnB4,MnB4}. CrB$_4$ has a crystal structure closely related to that of MnB$_4$, but possesses higher crystalline symmetry. The absence of superconductivity in MnB$_4$ at ambient pressure has been mainly associated with its low density of states (DOS) near the Fermi level, which increases substantially under pressure before superconductivity emerges. In contrast, CrB$_4$ exhibits a significantly higher DOS at the Fermi level already at ambient pressure\cite{Hou2026}. These observations suggest that CrB$_4$ may provide a promising material platform for unconventional superconductivity promoted by altermagnetic spin fluctuations without the need for external pressure. 

\begin{figure}
	\centering
	\includegraphics[width=9cm]{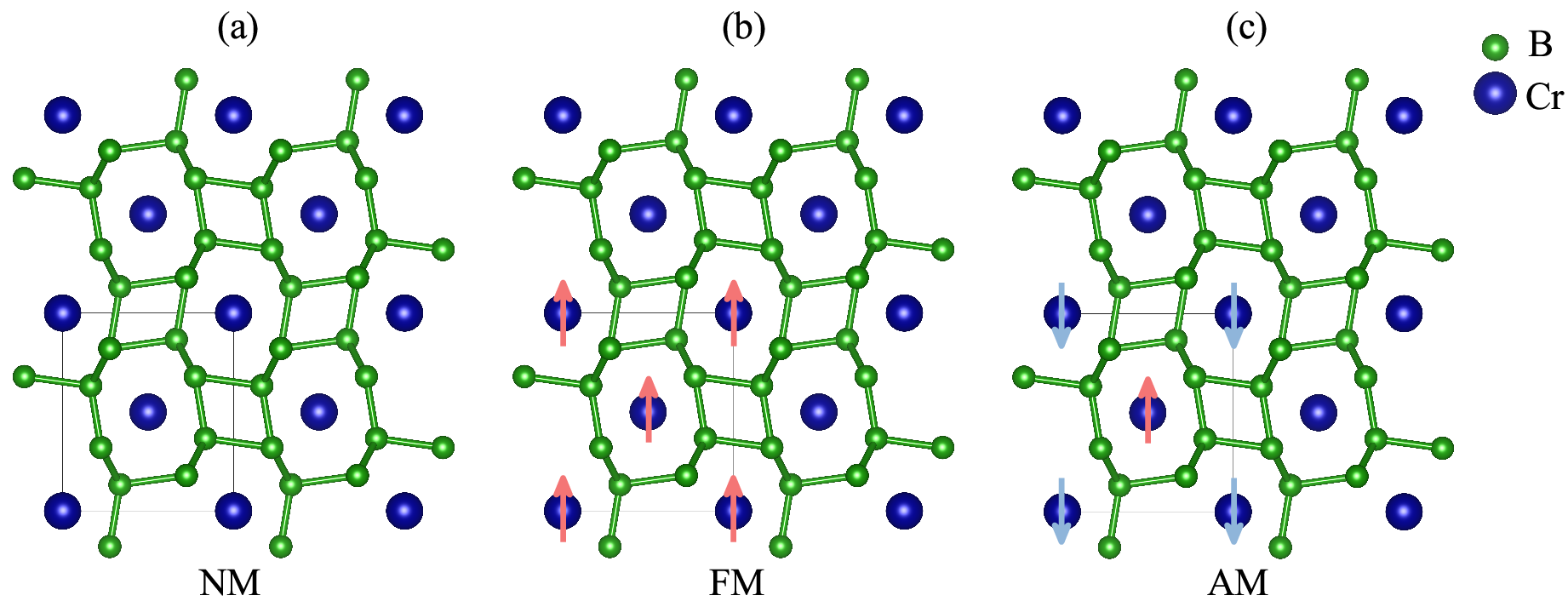}
	\includegraphics[width=9cm]{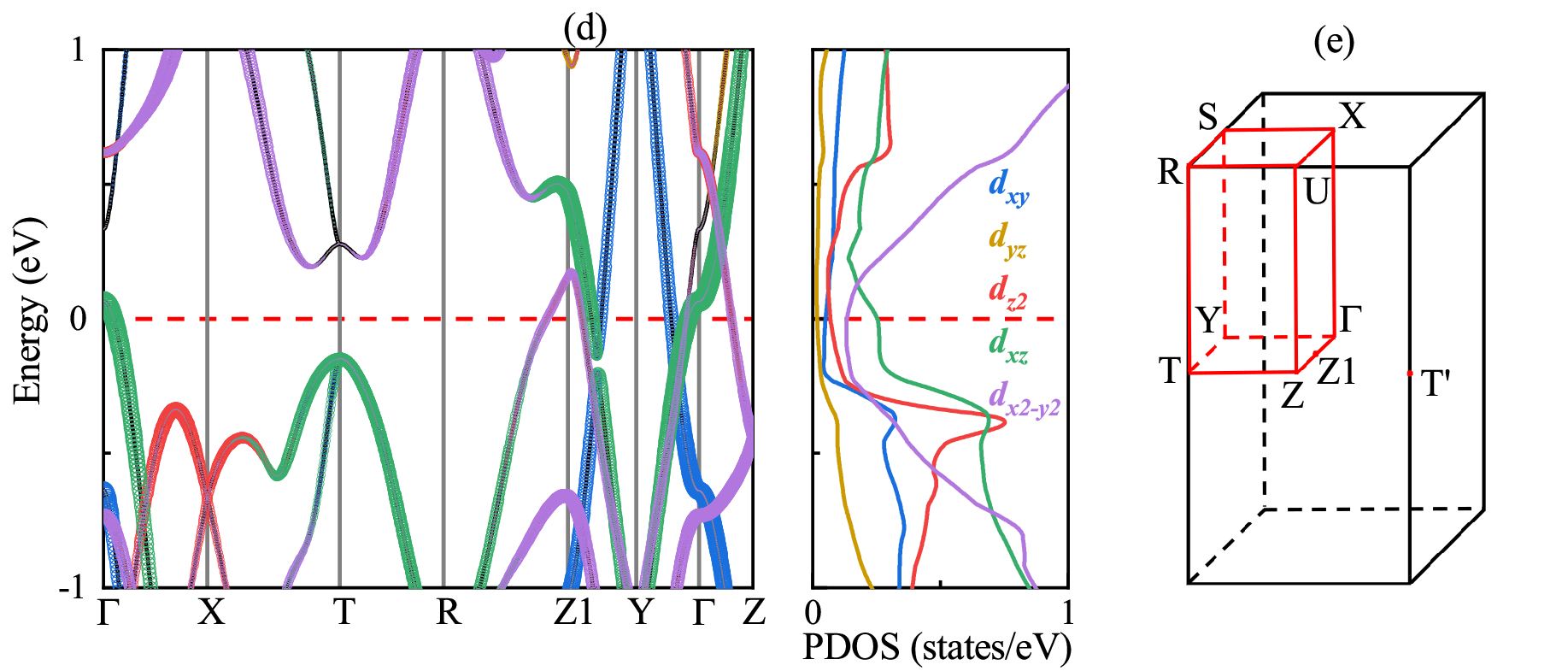}
	\caption{(a) The top view Orthorhombic CrB$_4$ crystal structure and the nonmagnetic (NM) configuration. (b) Ferromagnetic (FM) configuration. (c) Altermagnetic (AM) configuration. (d) Orbital-projected electronic band structure and DOS. (e) Bulk Brillouin zone and the high-symmetry path.}
	\label{1}
\end{figure}

Orthorhombic CrB$_4$ has been synthesized in single-crystalline form \cite{Andersson1968,Knappschneider2013,Niu2012}, and its topological electronic properties have recently been investigated theoretically \cite{Hou2026}. CrB$_4$ crystallizes in the centrosymmetric nonsymmorphic space group $Pnnm$ (No.~58, $oP10$), with crystallographic point group $D_{2h}$ ($mmm$). Excluding lattice translations, a convenient set of generators for this space group is $\{C_{2x}|\frac{1}{2},\frac{1}{2},\frac{1}{2}\}$, $\{I|\mathbf{0}\}$, and $\{C_{2z}|\mathbf{0}\}$. After full structural optimization, we obtain lattice constants of $a=2.85$~\AA, $b=4.72$~\AA, and $c=5.47$~\AA, in good agreement with experimental measurements and previous first-principles calculations \cite{Niu2012,Wang2014CrB4,Zhang2016,Hou2026}. As shown in Fig.~\ref{1}(a), the primitive cell of CrB$_4$ contains two Cr atoms and eight B atoms. Distorted boron octagons form a covalent framework surrounding the two Cr sites located at $r_A=(0,0,0)$ and $r_B=(1/2,1/2,1/2)$.

Magnetic-susceptibility measurements show no clear intrinsic long-range magnetic-ordering transition in CrB$_4$ over the temperature range of $4.2$--$400~\mathrm{K}$, indicating that it behaves experimentally as an approximately Pauli-paramagnetic metal. Motivated by this observation, we first calculated the band structure and orbital-projected DOS of nonmagnetic CrB$_4$, as shown in Fig.~\ref{1}(d). Multiple bands cross the Fermi level, confirming the metallic character of CrB$_4$, in agreement with previous theoretical calculations and transport measurements. The orbital-weight and orbital-projected DOS analyses further show that the low-energy states near the Fermi level are dominated by the Cr $d_{z^2}$, $d_{xz}$, $d_{x^2-y^2}$, and $d_{xy}$ orbitals. Owing to the relatively localized character of the Cr-$3d$ orbitals, electronic-correlation effects cannot be neglected and may drive magnetic instabilities. Combined with the experimental absence of static long-range magnetic order, these results suggest that CrB$_4$ may lie close to a magnetic instability and consequently host pronounced spin fluctuations. This provides a physical basis for further exploring altermagnetic spin fluctuations and the unconventional superconducting pairing that they may mediate.

To examine whether CrB$_4$ is close to a latent magnetic instability, we further employ the DFT+$U$ approach, consistent with the method previously used to investigate the hidden magnetic instability in MnB$_4$. The on-site Hubbard $U$ correction enhances the localization of the Cr-$3d$ electrons and their tendency to form local magnetic moments, thereby stabilizing candidate long-range magnetic states that may be difficult to obtain within conventional DFT and allowing the most favorable magnetic configuration to be identified. It should be emphasized that the value of $U$ used here is not regarded as a quantitatively exact measure of the screened Coulomb interaction in the material, but rather as a continuously tunable theoretical parameter. By systematically varying $U$ and comparing the energies of competing magnetic configurations, we can determine the critical interaction strength for the onset of long-range magnetic order and identify the preferred magnetic structure, thereby assessing the proximity of CrB$_4$ to magnetic criticality.

\begin{figure}
	\centering
	\includegraphics[width=6cm]{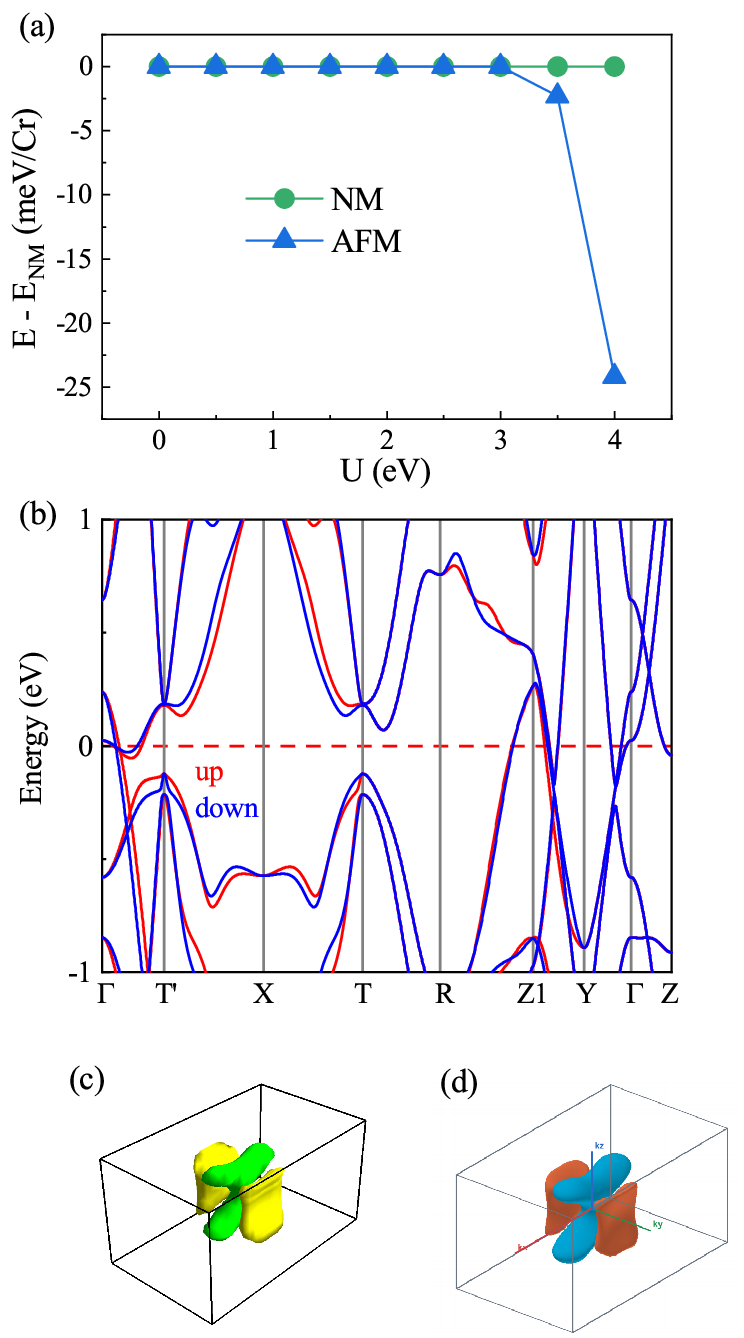}
	\caption{ (a) The relative energies of the FM and AM branches relative to the independently converged NM state as functions of $U$ at 0~GPa, (b) Band structure at $U_{\rm eff}=3.5$~eV, red and blue in (b) the spin up and down, respectively. (c) First-principles and (d) Tight-binding Fermi surfaces. The color represents two bands crossing through the Fermi level.}
	\label{3}
\end{figure}

We then employ the DFT+$U$ method to investigate the latent magnetic orders in CrB$_4$. Specifically, we initialize the calculations with nonmagnetic (NM), ferromagnetic (FM), and antiferromagnetic (AFM) configurations and calculate their total energies as functions of the effective Hubbard parameter $U_{\rm eff}$. Taking the self-consistently converged NM state as the energy reference, we define the relative energies of the different magnetic states as
\begin{equation}
\Delta E_X(U_{\rm eff})
=
E_X-E_{\rm NM},
\qquad
X\in\{\mathrm{FM},\mathrm{AFM}\}.
\label{eq:energy_reference}
\end{equation}

For $U_{\rm eff}<3$~eV, all calculations initialized with magnetic configurations converge self-consistently to the NM ground state. When $U_{\rm eff}>3$~eV, a stable AFM solution emerges and becomes energetically lower than the NM state. Notably, throughout the investigated range of $U_{\rm eff}$, calculations initialized in the FM configuration consistently converge to the NM state, indicating that CrB$_4$ does not support a stable FM solution. At $U_{\rm eff}=3.5$~eV, the AFM state is only approximately $2$~meV/Cr lower in energy than the NM state. This small energy difference indicates that CrB$_4$ lies close to an AFM instability.

Further symmetry analysis shows that the two Cr sublattices carrying opposite spin moments in this AFM state are related by the nonsymmorphic twofold rotation operations $\left\{C_{2x}\middle|\frac{1}{2},\frac{1}{2},\frac{1}{2}\right\}$ and $\left\{C_{2y}\middle|\frac{1}{2},\frac{1}{2},\frac{1}{2}\right\}$, rather than by spatial inversion or a fractional translation alone. According to the spin-symmetry classification of altermagnetism, this AFM state belongs to a $d$-wave altermagnetic state. To further examine its characteristic altermagnetic electronic structure, we calculate the spin-resolved band structure at $U_{\rm eff}=3.5$~eV, as shown in Fig.~\ref{3}(b). Pronounced nonrelativistic spin splitting is observed along the $T$--$X$--$T$ paths, and its momentum dependence is consistent with the symmetry analysis of $d$-wave altermagnetism. The symmetry analysis and spin-resolved band structure therefore consistently identify this AFM state as a $d$-wave altermagnetic state.

Combined with the experimentally observed paramagnetic metallic behavior, these results suggest that CrB$_4$ may lie on the paramagnetic side of a $d$-wave altermagnetic instability and host pronounced low-energy altermagnetic spin fluctuations. This provides direct motivation for investigating whether such fluctuations can mediate unconventional superconducting pairing.

\begin{figure}
	\centering
	\includegraphics[width=9cm]{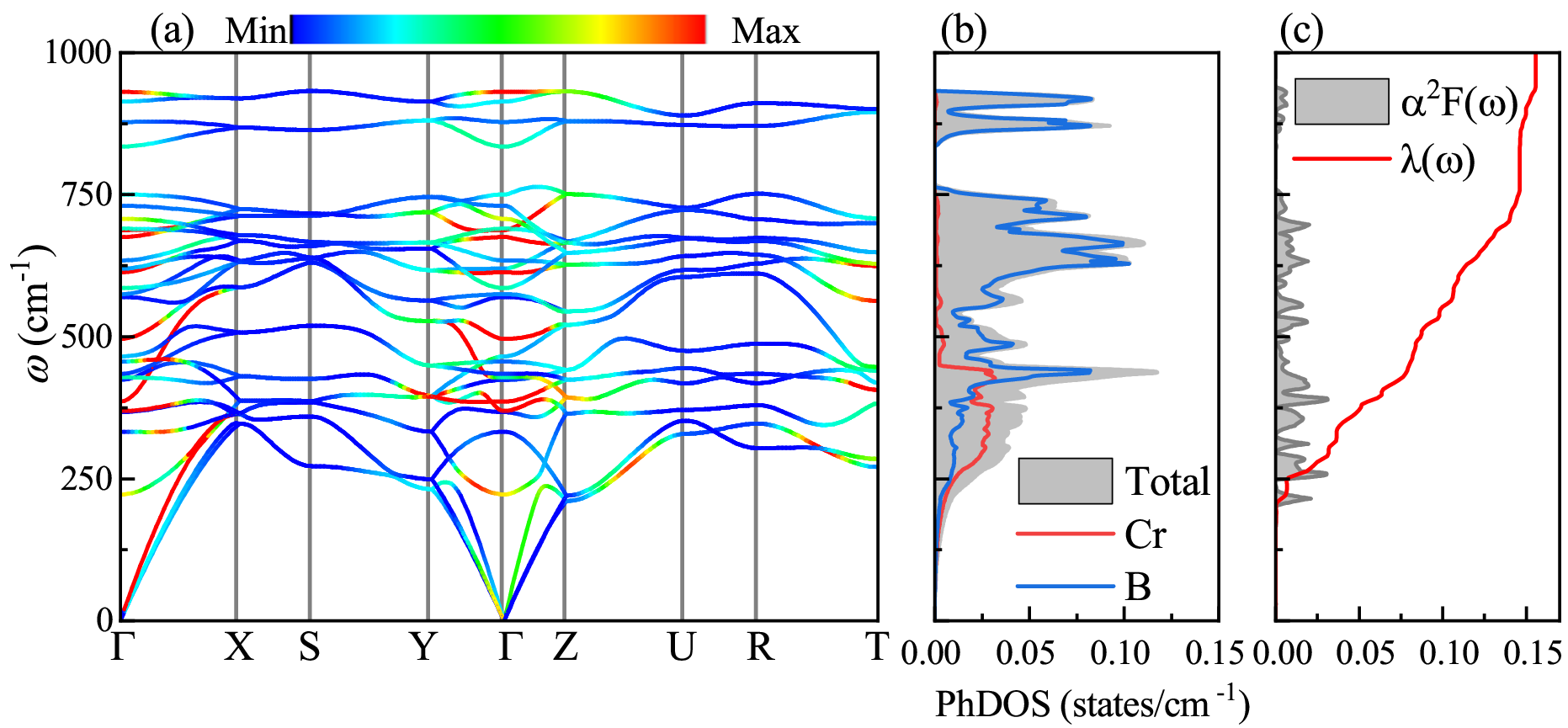}
	\caption{ Phonon dispersion weighted by the magnitude of $\lambda_{\textbf{q}\nu}$ (EPC for phonon mode ${\textbf{q}\nu}$), Phonon DOS, Eliashberg spectral function $\alpha^{2}F (\omega)$, and EPC $\lambda (\omega)$ for CrB$_4$ at ambient pressure.}
	\label{2}
\end{figure}

In addition, to assess and rule out the possibility that conventional EPC is the dominant source of superconducting pairing in CrB$_4$, we calculate the EPC of the nonmagnetic (NM) phase at ambient pressure and $U=0$~eV and estimate the corresponding superconducting transition temperature $T_c$. As shown in Fig.~\ref{2}, the calculated EPC constant is only $\lambda=0.15$, indicating that conventional EPC in this system is weak. By inserting the Eliashberg spectral function $\alpha^2F(\omega)$ into the Allen--Dynes-modified McMillan formula, we obtain a $T_c$ close to $0$~K. Therefore, within the phase and parameter regime considered here, conventional phonon-mediated pairing is unlikely to produce an appreciable superconducting transition temperature in CrB$_4$.

\textit{Dominant pairing channel.} To investigate whether altermagnetic spin fluctuations can mediate unconventional superconducting pairing, we construct a material-specific tight-binding model for CrB$_4$. As shown in Fig.~\ref{1}(d), the Cr-$3d_{z^2}$, $3d_{xz}$, $3d_{x^2-y^2}$, and $3d_{xy}$ orbitals provide the dominant states near the Fermi level. Accordingly, we construct a material-specific low-energy Hamiltonian using four Cr-centered maximally localized Wannier functions for each of the two Cr sites \cite{MarzariVanderbilt1997,Souza2001,Marzari2012,Mostofi2014,Sakuma2013},
\begin{equation}
 \ell=\left(d_{z^2}^{A},d_{xz}^{A},d_{x^2-y^2}^{A},d_{xy}^{A},
 d_{z^2}^{B},d_{xz}^{B},d_{x^2-y^2}^{B},d_{xy}^{B}\right).
 \label{eq:basis}
\end{equation}

The tight-binding Hamiltonian is
\begin{align}
 H_0&=\sum_{\bm k\sigma}\sum_{\ell\ell'}
 \big[h_{\ell\ell'}(\bm k)-\mu\delta_{\ell\ell'}\big]
 c^\dagger_{\bm k\ell\sigma}c_{\bm k\ell'\sigma},\nonumber\\
 h_{\ell\ell'}(\bm k)&=\sum_{\bm R}
 \frac{H_{\ell\ell'}(\bm R)}{d_{\bm R}}
 e^{i2\pi\bm k\cdot\bm R},
 \label{eq:H0}
\end{align}
As shown in Fig.~S1 of the Supplemental Material (SM) \cite{SM}, the Wannier-interpolated bands closely reproduce the DFT bands throughout the selected low-energy window. Because the subsequent magnetic-response and superconducting-pairing calculations are particularly sensitive to the electronic structure near the Fermi level, we further compare the Fermi surfaces obtained using the two methods. The DFT calculations show that the two bands crossing the Fermi level form a hole pocket centered at $\Gamma$ and an electron pocket centered along the $\Gamma$--$Y$ line, as shown in Fig.~\ref{3}(c). The corresponding Wannier model accurately reproduces the topology, Brillouin-zone locations, and overall shapes of these two three-dimensional Fermi-surface pockets, as shown in Fig.~\ref{3}(d). The close agreement in both the band dispersions and Fermi-surface structures demonstrates that the two-Cr, eight-orbital tight-binding Hamiltonian provides a reliable description of the low-energy DFT electronic structure of CrB$_4$ and serves as a sound basis for the subsequent magnetic-response and superconducting-pairing calculations.

Starting from the validated Hamiltonian $H_0$, the normal-state Green function and the static four-index bare susceptibility are defined as
\begin{align}
	G^0(\bm k,i\omega_n)&=\left[(i\omega_n+\mu)I_{8}-h(\bm k)\right]^{-1},
	\label{eq:G0}\\
	\chi^0_{\ell_1\ell_2\ell_3\ell_4}(\bm q)
	&=-\frac{T}{N_k}\sum_{\bm k,n}
	G^0_{\ell_3\ell_1}(\bm k+\bm q,i\omega_n)
	G^0_{\ell_2\ell_4}(\bm k,i\omega_n).
	\label{eq:chi0}
\end{align}
The Matsubara summation and the explicit band representation of the four-index susceptibility are derived in Sec.~III of the SM~\cite{SM}.  

The orbital-sublattice parts of the uniform and intra-unit-cell staggered longitudinal-spin vertices are $M_{\rm FM}=\tau_0\otimes I_{4}$ and $M_{\rm AM}=\tau_z\otimes I_{4}$, respectively. Using the same vertex normalization, their projected responses are $\chi^0_{\rm AM}(0)=0.879$ and $\chi^0_{\rm FM}(0)=0.406$. Therefore, the bare particle-hole response is dominated by the intra-unit-cell staggered magnetic-fluctuation channel, consistent with the magnetic tendency revealed by the DFT+$U$ calculations.

\begin{figure}
	\centering
	\includegraphics[width=9cm]{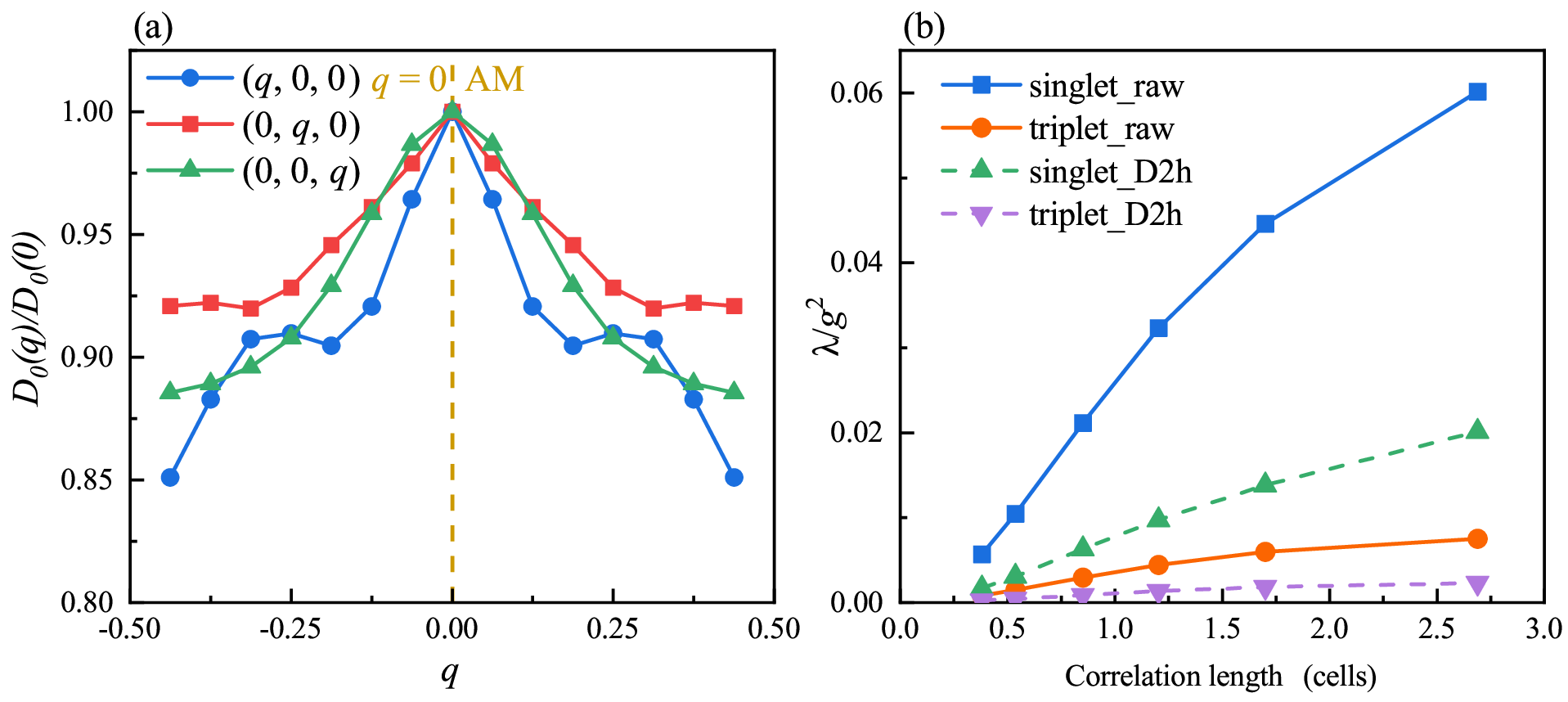}
	\caption{ (a) Principal-axis cuts of the normalized static altermagnetic fluctuation propagator $D_0(\bm q)/D_0(\bm 0)$, calculated on a $16^3$ momentum mesh.  (b) Leading eigenvalues of the linearized multiorbital gap equation $\lambda_\Gamma/g^2$ as functions of the geometric-mean correlation length $\xi_{\rm geom}$.}
	\label{5}
\end{figure}

To determine the orbital structure, we introduce an orthonormal 16-element Hermitian basis \(B_\mu\) in the four-
orbital space and construct
\begin{equation}
	\mathcal B_\mu=\frac{\tau_z\otimes B_\mu}{\sqrt2},\qquad
	\Xi^0_{\mu\nu}(\bm q)=\mathcal B_\mu^\dagger\chi^0(\bm q)\mathcal B_\nu.
	\label{eq:modebasis}
\end{equation}
The leading eigenvector \(v_\mu\) of \(\Xi^0(\mathbf0)\) defines the normalized orbital matrix
\begin{equation}
	W_{\rm orb}=\sum_{\mu=1}^{16}v_\mu B_\mu,\qquad
	\operatorname{Tr}(W_{\rm orb}^\dagger W_{\rm orb})=1.
	\label{eq:Worb}
\end{equation}
The construction and orbital composition of $W_{\rm orb}$ are provided in Sec.~IV of the SM~\cite{SM}. The sublattice-orbital vertex and its bare projected response are $\mathcal M=(\tau_z\otimes W_{\rm orb})/\sqrt2$ and $D_0(\bm q)=\mathcal M^\dagger\chi^0(\bm q)\mathcal M$, respectively. The two leading eigenvalues at $\bm q=0$ are 0.32479 and 0.31436~eV$^{-1}$. Their small 3.2\% separation motivates an additional multimode calculation, reported in the SM \cite{SM}. We first define a one-mode reference through the Stoner resummation
\begin{equation}
	D_\eta(\bm q)=\frac{D_0(\bm q)}
	{1-I_\eta D_0(\bm q)},\qquad
	I_\eta=\frac{\eta}{D_0(0)},\quad 0\le\eta<1,
	\label{eq:Deta}
\end{equation}
Here, \(\eta\) is a dimensionless Stoner control parameter, while \(1-\eta\) measures the distance from the instability, is distinct from the \(U_{\mathrm{eff}}\) used in DFT+\(U\). On the sampled \(16^3\) mesh, the staggered response is maximal at \(\mathbf q\) = 0 and retains substantial finite-\(\mathbf q\) weight as shown in Fig.~\ref{5}(a).

Electrons couple to the collective altermagnetic mode through
\begin{equation}
	H_{e\phi}=g\sum_{kq,a}\phi^a(q)
	c^\dagger_{k+q}\big[\mathcal M\otimes\sigma^a\big]c_k,
	\qquad a=x,y,z.
	\label{eq:ephi}
\end{equation}
Integrating out the Gaussian field produces an effective Cooper interaction proportional to \(g^2D(\mathbf q)\). After antisymmetrizing the direct and exchange processes, the spin contractions are \((-3,+3)\) in the singlet sector and \((+1,+1)\) in the triplet sector. Because the normal-state Hamiltonian and fluctuation interaction are SU(2) invariant, the three triplet projections remain degenerate in the absence of spin–orbit coupling.

The linearized gap equation is
\begin{equation}
	\lambda_\Gamma\Delta_i^\Gamma
	=-\sum_jK_{ij}^\Gamma\Delta_j^\Gamma,
	\label{eq:gap}
\end{equation}
where \(\Gamma=s,t\) and \(i=(n,\mathbf k)\) labels a band and momentum point within the pairing shell. The kernel includes the energy-integration weights and multiorbital coherence factors. The derivation of the static multiorbital kernel and its numerical implementation are provided in Secs.~V-VIII of the SM \cite{SM}.

As a symmetry-sensitivity test, we additionally solve a \(D_{2h}\)-averaged pairing kernel
\begin{equation}
	K^{D_{2h}}=\frac1{8}\sum_{R\in D_{2h}}P_R^\dagger K P_R.
	\label{eq:kernelsym}
\end{equation}
In the adopted symmetry-compatible intraband gauge, \(P_R\) reduces to a momentum–band permutation and satisfies the \(D_{2h}\) multiplication rules on the retained set. The common prefactor \(g^2\) rescales the eigenvalues but does not change their ordering or normalized eigenvectors.

The leading result is a robust singlet-triplet hierarchy. Over $\xi_{\rm geom}=0.380$--$2.690$ primitive cells, the singlet eigenvalue remains larger than the triplet eigenvalue, as shown in Fig.~\ref{5}(b). A $D_{2h}$-averaged sensitivity calculation gives the nearly identical ratio $\lambda_t/\lambda_s=0.137$. An independent six-mode calculation confirms that the singlet remains leading, demonstrating that the hierarchy is insensitive to the magnetic-mode truncation. Therefore, the singlet remains leading under changes in the correlation length, symmetry treatment, and number of retained magnetic modes.

The group-averaged singlet belongs to the fully symmetric $A_g$ sector. An illustrative short-range decomposition on eight body-diagonal $A$--$B$ bonds gives
\begin{equation}
 P_{A_g}:P_{B_{2g}}:P_{B_{3g}}:P_{B_{1g}} = 1:0.086:0.053:0.010,
 \label{eq:short_range}
\end{equation}
with the leading basis function
\begin{equation}
 \phi_{A_g}(\bm k) = \cos(\pi k_x)\cos(\pi k_y)\cos(\pi k_z).
 \label{eq:Ag_form_factor}
\end{equation}
This finite-bond form factor represents an extended-$s$ state. Taken together, the weak EPC, enhanced staggered response, and mode-stable singlet hierarchy favor electronically mediated singlet pairing within the adopted altermagnetic-fluctuation model. The short-range analysis further identifies extended-\(s\), \(A_g\) pairing as a plausible candidate for CrB\(_4\).

\textit{Conclusion.} We identify orthorhombic CrB$_4$, which has already been synthesized in single-crystalline form, as an experimentally accessible material platform for exploring unconventional superconductivity mediated by altermagnetic spin fluctuations at ambient pressure. Magnetic-susceptibility measurements show that CrB$_4$ behaves as a paramagnetic metal under ambient conditions, while DFT+$U$ calculations further reveal that it lies close to a $d$-wave altermagnetic instability. Meanwhile, the weak EPC and the resulting nearly zero conventional $T_c$ indicate that phonon-mediated pairing is unlikely to be the dominant mechanism for producing appreciable superconductivity in this system.
Based on a material-specific two-Cr, eight-orbital low-energy Hamiltonian, we find that the bare particle--hole response is dominated by the intra-unit-cell staggered magnetic channel. Calculations of the linearized multiorbital gap equation further show that even-parity spin-singlet pairing consistently remains leading over the competing spin-triplet channels across the investigated correlation-length range and under different mode truncations and pairing-kernel symmetrization procedures. The short-range exchange analysis further supports a fully symmetric $A_g$ extended-$s$-wave state as a plausible leading pairing candidate. Taken together, these results favor electronically mediated spin-singlet pairing driven by altermagnetic spin fluctuations in CrB$_4$.

\begin{acknowledgments}
This work was financially supported by the National Natural Science Foundation of China (Grant No.~12674315, No.~12434009, No.~62476278), the National Key R$\&$D Program of China (Grant No.~2024YFA1408601), the Fundamental Research Funds for the Central Universities, and the Research Funds of Renmin University of China (Grant No.~24XNKJ15). Computational resources have been provided by the Physical Laboratory of High Performance Computing at Renmin University of China.

S.-X. Q. and P.-J. G. contributed equally to this work.
\end{acknowledgments}

\bibliography{CrB4_references}

\end{document}